\documentclass[reprint,superscriptaddress,amsmath,amssymb,aps,prb,floatfix,longbibliography]{revtex4-2}
\usepackage{ifpdf}
\usepackage{braket}
\usepackage{amsmath,amssymb,amsfonts}
\usepackage{amsthm}
\usepackage{xcolor}
\usepackage[colorlinks=true,linkcolor=blue,citecolor=blue,breaklinks]{hyperref}
\usepackage{graphicx}
\usepackage{bm}
\usepackage{mathtools}


\newcommand{\UQFT}{U_{\mathrm{QFT}}}

\begin{document}

\title{Realization of Qubit-Oscillator State Transfer and Algorithm Primitives on a Programmable Hybrid Quantum Processor}

\author{Xingxin Liu${}^*$}
\affiliation{Joint Quantum Institute and Department of Physics, University of Maryland, College Park, MD 20742, USA}
\affiliation{National Quantum Laboratory (QLab), University of Maryland, College Park, MD 20742, USA
}

\author{Shubdeep Mohapatra}
\affiliation{Department of Electrical and Computer Engineering, North Carolina State University, Raleigh, NC 27606, USA}

\author{Anton Than}
\affiliation{Joint Quantum Institute and Department of Physics, University of Maryland, College Park, MD 20742, USA}
\affiliation{National Quantum Laboratory (QLab), University of Maryland, College Park, MD 20742, USA
}

\author{Joel Bierman}
\affiliation{Department of Electrical and Computer Engineering, North Carolina State University, Raleigh, NC 27606, USA}

\author{Huiyang Zhou}
\affiliation{Department of Electrical and Computer Engineering, North Carolina State University, Raleigh, NC 27606, USA}

\author{Alaina M. Green}
\affiliation{Joint Quantum Institute and Department of Physics, University of Maryland, College Park, MD 20742, USA}
\affiliation{National Institute of Standards and Technology, Gaithersburg, Maryland 20899, USA
}

\author{Yuan Liu}
\affiliation{Department of Electrical and Computer Engineering, North Carolina State University, Raleigh, NC 27606, USA}
\affiliation{Department of Computer Science, North Carolina State University, Raleigh, NC 27606, USA}
\affiliation{Department of Physics and Astronomy, North Carolina State University, Raleigh, NC 27607, USA}

\author{Norbert M. Linke}
\affiliation{Joint Quantum Institute and Department of Physics, University of Maryland, College Park, MD 20742, USA}
\affiliation{National Quantum Laboratory (QLab), University of Maryland, College Park, MD 20742, USA
}

\date{\today}
\begin{abstract}
Hybrid spin–boson architectures combine discrete-variable (DV) qubits with continuous-variable (CV) bosonic modes, providing access to large Hilbert spaces and additional encoding resources for quantum information processing. Coherent interconversion between these encodings enables the combination of their complementary control and measurement capabilities, such as accessing CV-encoded information through qubit readout. Here, we experimentally realize bidirectional DV–CV state transfer on a trapped-ion quantum processor with up to four spin qubits and one phonon mode. DV computational-basis amplitudes are encoded in oscillator wavepackets centered on a position grid; conversely, samples of the oscillator position wavefunction are encoded in qubit amplitudes.
We further combine both state-interconversions with a phase-space rotation of the oscillator that implements a DV quantum Fourier transform. This work establishes an experimental interface between qubit and oscillator encodings, and provides a basis for enhancing the power of quantum processors with hybrid quantum applications.
\end{abstract}

\maketitle

\section{Introduction}\label{sec: intro}

Hybrid quantum architectures that contain information carriers with both continuous variable (CV, oscillator, boson, qumode) and discrete variable (DV, qubit) degrees of freedom comprise a growing area of research~\cite{liu_hybrid_2026, kemper_hybrid_2025, buck_continuous_2021} with applications in bosonic quantum error correction~\cite{ni_beating_2023, sivak_real-time_2023,brock_quantum_2025} , quantum simulation of lattice gauge theories~\cite{SNP,saner2025real, asaduzzaman2026hybrid, jha_toward_2024,s5bn-z4jq} and molecular systems~\cite{dutta2025simulating,vu2025computational,malpathak2025simulating}. The high-dimensional nature of bosonic oscillators gives rise to distinct advantages over qubit-only architectures. For example, encoding and manipulating bosons using qubits only requires a polylogarithmic gate count overhead in the Fock level truncation used~\cite{lu2026efficient}. At the level of error correction, a single oscillator can be used to efficiently encode a logical qubit or qudit using a bosonic code such as the GKP code~\cite{gottesman_encoding_2001, grimsmo_quantum_2021, lin_closest_2023, hastrup_analysis_2023} or the cat code~\cite{albert_pair-cat_2019, lee_fault-tolerant_2024}. Experimental demonstrations of qubit-oscillator systems have included extending the lifetime of logical qubits and qudits using bosonic codes~\cite{ni_beating_2023, brock_quantum_2025} as well as simulating quantum systems such as the vibrational modes of molecules~\cite{whitlow_simulating_2023,PhysRevX.13.011008} and various quantum field theories such as the Abelian Higgs model~\cite{asaduzzaman2026hybrid}, the Yukawa model ~\cite{Yukawa} and $\mathbb{Z}_2$ lattice gauge theories ~\cite{SNP}.

The efficient transfer of information between qubits and oscillators~\cite{qftwithoscillator, hastrup_universal_2022, chen_experimental_2026} has the potential to expand the utility of accessing qubits and qumodes simultaneously. For example, state transfer is one mechanism to achieve distributed quantum computing~\cite{main_distributed_2025}. Another potential use case of state transfer is accelerating certain quantum logical primitives (quantum arithmetic logic units, or ALUs) on qubits by using qumodes as ancillas~\cite{xm61-ytf7,1496-tlmm,ranjan2026gate,chandramouli2026provable,hu2025dilation, Than2025}. Ref.~\cite{qftwithoscillator} developed the theory of this concept using the quantum Fourier transform (QFT) as an example. One converts a qubit state to an oscillator state and performs the appropriate logical operations on the oscillator with lower cost as compared to the qubits, before transferring the state back. Implementing QFT on qubits requires $\mathcal{O}(n^2)$ controlled rotation gates on $n$ qubits to realize exactly and $\mathcal{O}(nlog(n/\epsilon) + log(n/\epsilon )log(\tfrac{log(n/\epsilon)}{\epsilon}))$ T-gates to implement approximately~\cite{nam2020approximate}, but can be implemented on an oscillator using a single free-evolution gate. This opens the door to more sophisticated CV-DV quantum computing wherein we strategically schedule logical primitives according to whether they are better handled by oscillators or qubits.

State transfer was formulated in terms of sequences of controlled displacement gates in Ref.~\cite{hastrup_universal_2022} and later
generalized in Refs.~\cite{qftwithoscillator,singh2025towards}.
As illustrated in Figure 1 (a), the method works by encoding the coefficients of an oscillator wavefunction expressed in a basis of wavepackets separated by distance $\Delta$ in position space to a register of $n$ qubits. This encoding is approximate due to the finite wavepacket separation and the discretization to a fixed number of qubit states and the error decreases exponentially with the number of qubits.

The challenge of implementing this state transfer protocol on near-term devices is determining how to optimally balance this algorithmic error against the experimental errors associated with controlling a larger number of qubits $n$~\cite{hastrup_universal_2022,qftwithoscillator}. Recently, Ref.~\cite{chen_experimental_2026} has realized the CV-DV transfer protocol on a photonic platform. However, an experimental demonstration of arithmetic operations such as QFT has not been established.

\begin{figure*}
    \centering
    \includegraphics[width=1.0\textwidth]{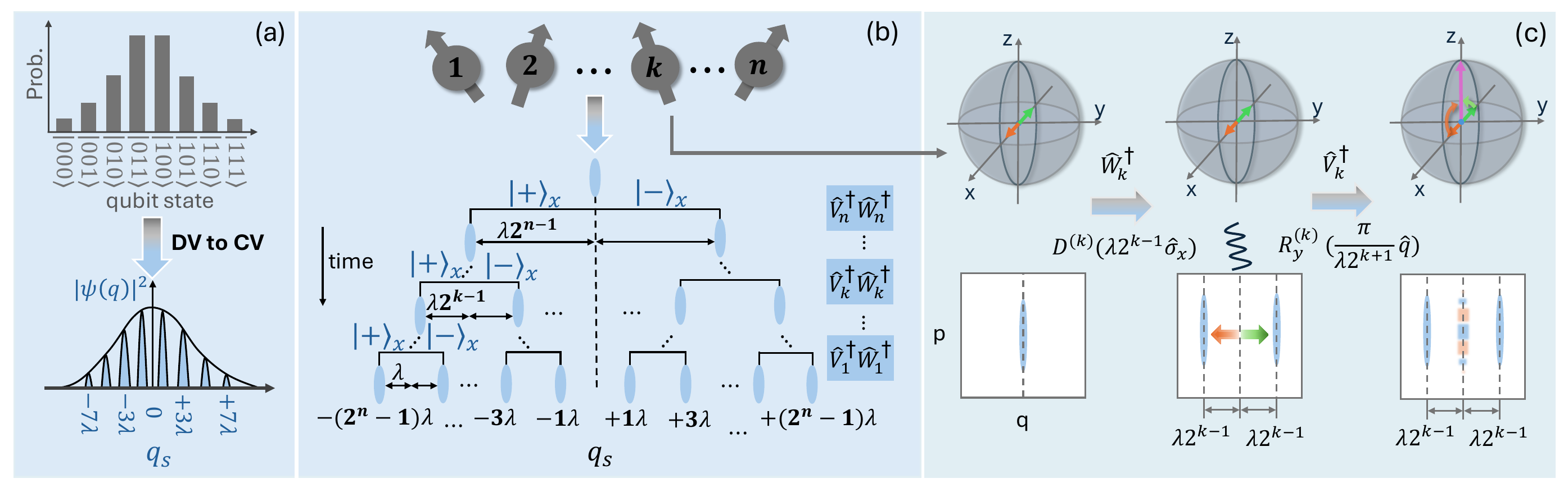}
    \caption{\textbf{Conceptual illustration of the DV-to-CV state-transfer protocol:}(a)Mapping a discrete encoded quantum state onto a set of wavepackets in continuous position space. (b) Schematic illustration of the time evolution of  DV-to-CV transfer operation. $\lambda = \Delta/2$ here.(c) Illustration of the effect of a single
$\hat{V}_k^\dagger\hat{W}_k^\dagger$ step on both
the qubit and oscillator degrees of freedom.}
    \label{fig:concept}
\end{figure*}

In this work, we experimentally realize the state transfer process for one qumode and up to four qubits on a qubit-oscillator hybrid quantum computer based on trapped ions. We encode the qubits in the valence electronic state of the ions and the qumode in one collective motional mode of the ion chain. Using bidirectional state transfers as subroutines, we experimentally realize the quantum Fourier transform on one and two data qubits. Our results demonstrate the first realization of a programmable qubit-oscillator computation primitive, paving the way for more advanced hybrid CV-DV ALU development in the future.

The remainder of this paper is structured as follows. In Sec.~\ref{sec:ADDA theory} we introduce the framework for quantum state transfer between DV and CV systems. In Sec.~\ref{sec:QFT theory} we show how state transfer combined with a single phase-space rotation of the oscillator realizes QFT on the qubits.

In Sec.~\ref{sec:hardware} we provide a brief description of the hybrid quantum processor used, including our native gate set and state preparation and readout protocols. In Sec.~\ref{sec:ADDA exp} we present the explicit algorithmic description, gate decomposition and experimental implementation of DV/CV and CV/DV conversion, respectively. The algorithmic primitive, a hardware-efficient implementation of QFT, is detailed in Sec.~\ref{sec:QFT}. Sec.~\ref{sec:Discussion} provides an outlook for implementing larger-scale CV-DV-hybrid algorithms on programmable quantum hardware.

\section{Continuous Variable and Discrete Variable Interconversion}
\label{sec:ADDA theory}

The building block of the protocols demonstrated here is a deterministic, unitary map that transfers the state of an $n$-qubit register to a single oscillator mode, together with its inverse, which transfers the encoded oscillator state back to qubits. Following Ref.~\cite{qftwithoscillator}, we refer to these operations as DV-to-CV and CV-to-DV conversion, respectively. In the ideal limit, DV-to-CV conversion implements
\begin{equation}
    \hat{U}_{\mathrm{DV}\rightarrow\mathrm{CV}}
    \ket{\psi}_{Q}\ket{0,\Delta}_{O}
    \simeq
    \ket{\mathbf{0}}_{Q}\ket{\psi}_{O},
    \label{eq:da-definition}
\end{equation}
where $Q$ and $O$ denote the qubit and oscillator registers, $\ket{\mathbf{0}}_{Q}=\ket{0}^{\otimes n}$, and $\Delta$ is the spacing between neighboring encoded oscillator positions. The essential requirement is that the qubits and oscillator become disentangled at the output. Residual entanglement would retain part of the transferred information in correlations between the registers, rather than entirely within the oscillator. A protocol that merely correlates the two registers therefore does not constitute a complete state transfer. Since the map is unitary, its inverse performs CV-to-DV conversion on the corresponding encoded oscillator states. The transfer sequence acts naturally on a basis $\{\ket{\phi_s}\}$ related to the computational basis. Each $\ket{\phi_s}$ is a product state of $\hat{\sigma}_x$ eigenstates, labeled by an integer $s=0,\ldots,2^n-1$. The required basis transformation factorizes into single-qubit operations and a reversal of qubit ordering $P_{\leftrightarrow}$~\cite{qftwithoscillator}:
\begin{equation}
    \hat{T}
    =
    \left[
        (H\hat{\sigma}_x)^{\otimes(n-1)}\otimes I
    \right]
    H_n
    \hat{\sigma}_z^{(1)}
    \hat{\sigma}_z^{(n)}
    P_{\leftrightarrow}.
    \label{eq:basis-change}
\end{equation}
Here, $n$ is the number of qubits, $H$ denotes the single-qubit Hadamard gate, $H_n$ acts only on qubit $n$, and $\hat{\sigma}_z^{(1)}$ and $\hat{\sigma}_z^{(n)}$ are Pauli gates $Z$ that act on qubits $1$ and $n$, respectively.
With the operators applied from right to left, $\hat{T}$ maps each computational-basis state $\ket{s}$ to $\ket{\phi_s}$, up to a common global phase. Applying $\hat{T}$ before DV-to-CV conversion and $\hat{T}^{\dagger}$ after CV-to-DV conversion allows the input and output states to be specified in the computational basis. After the basis transformation, DV-to-CV conversion is implemented by
\begin{equation}
    \hat{U}_{\mathrm{DV}\rightarrow\mathrm{CV}}(\Delta,n)
    =
    \hat{V}_1^{\dagger}\hat{W}_1^{\dagger}
    \cdots
    \hat{V}_n^{\dagger}\hat{W}_n^{\dagger}.
    \label{eq:da-sequence}
\end{equation}
The gate pairs are applied in the order $j=n,\ldots,1$, with
$\hat{W}_j^{\dagger}$ followed by $\hat{V}_j^{\dagger}$ within
each pair. Explicitly, the operators $\hat{W}_j^{\dagger}$ and $\hat{V}_j^{\dagger}$ are:
\begin{equation}
    \hat{W}_j^{\dagger}
    =
    \exp\!\left[
        -i\epsilon_j\frac{\Delta}{2} 2^{j-1}
        \hat{p}\hat{\sigma}_x^{(j)}
    \right],
    \qquad
    \epsilon_j=
    \begin{cases}
        +1, & j<n,\\
        -1, & j=n,
    \end{cases}
    \label{eq:w-gate}
\end{equation}
and
\begin{equation}
    \hat{V}_j^{\dagger}
    =
    \exp\!\left[
        -\frac{i\pi}{2^{j}\Delta}
        \hat{q}\hat{\sigma}_y^{(j)}
    \right].
    \label{eq:v-gate}
\end{equation}
As shown in Figure 1 (b) and (c), the operation $\hat{W}_j^{\dagger}$ produces a spin-dependent position displacement, encoding the qubit's $\hat{\sigma}_x$ eigenvalue into a binary-weighted shift of the oscillator position $q$. The subsequent operation $\hat{V}_j^{\dagger}$ produces a position-dependent spin rotation designed to disentangle qubit $j$ from the oscillator and return it to $\ket{0}$. Together with $\hat{T}$, this sequence ideally associates each computational-basis label $s$ with a sinc-shaped oscillator wavepacket $\ket{g_{q_s}}$ centered at
\begin{equation}
    q_s
    =
    \Delta\left[
        s-\frac{2^n-1}{2}
    \right].
    \label{eq:grid-positions}
\end{equation}
The $2^n$ packet centers are separated by $\Delta$, forming a uniform grid around the origin. In the ideal transfer limit,
\begin{equation}
    \left(
        \sum_{s=0}^{2^n-1}c_s\ket{s}_{Q}
    \right)
    \ket{0,\Delta}_{O}
    \longrightarrow
    \ket{\mathbf{0}}_{Q}
    \sum_{s=0}^{2^n-1}c_s\ket{g_{q_s}}_{O}.
    \label{eq:coherent-transfer}
\end{equation}
Thus, each computational-basis amplitude becomes the coefficient of the corresponding oscillator wavepacket, preserving its amplitude and relative phase. In the actual protocol, the qubit register is returned only approximately to $\ket{0}^{\otimes n}$, and residual qubit--oscillator entanglement constitutes a transfer error. The DV-to-CV protocol requires the oscillator to be initialized in a reference state centered at the grid origin. For a grid spacing $\Delta$, the ideal reference state is a sinc wavefunction, $\ket{0,\Delta}^{\mathrm{sinc}}_{O}
\propto \int dq\,\mathrm{sinc}(\pi q/\Delta)\ket{q}_{O}$, whose translations by integer multiples of $\Delta$ are mutually orthogonal. Because this state has infinite energy and cannot be prepared experimentally, we instead initialize the oscillator in a finite-energy squeezed vacuum that approximates the central lobe of the sinc wavefunction. This approximation introduces nonzero overlap between neighboring translated wavepackets, which can be reduced by increasing the squeezing or the grid spacing $\Delta$. Analytical bounds on the fidelity of both DV-to-CV and CV-to-DV conversion, including the effects of finite squeezing, are given in Ref.~\cite{qftwithoscillator}.

CV-to-DV conversion reverses the transfer sequence:
\begin{equation}
    \left[
        \hat{U}_{\mathrm{DV}\rightarrow\mathrm{CV}}(\Delta,n)
    \right]^{\dagger}
    =
    \hat{W}_n\hat{V}_n
    \cdots
    \hat{W}_1\hat{V}_1.
    \label{eq:ad-sequence}
\end{equation}
The gate pairs are now applied in the order $j=1,\ldots,n$, with
$\hat{V}_j$ preceding $\hat{W}_j$. The operation $\hat{V}_j$
produces a position-dependent spin rotation, equivalently a
spin-dependent momentum kick, while $\hat{W}_j$ produces a
spin-dependent position displacement. The sequence retrieves the
encoded oscillator amplitudes into the $\{\ket{\phi_s}\}$ basis,
after which $\hat{T}^{\dagger}$ returns the qubits to the
computational basis.

The position-displacement magnitude is
\begin{equation}
    d_j=\frac{\Delta 2^{j-1}}{2},
\end{equation}
which doubles from one qubit to the next. During DV-to-CV conversion, these binary-weighted displacements associate the $2^n$ qubit-basis amplitudes with $2^n$ evenly spaced oscillator positions, with each qubit determining one binary digit of the position label. Because each qubit requires one gate pair, the gate count scales linearly with register size, while the largest displacement scales as $\mathcal{O}(\Delta 2^n)$~\cite{qftwithoscillator}.
\section{Quantum Fourier Transform on a Hybrid Quantum Processor }
\label{sec:QFT theory}
As shown in Ref.~\cite{qftwithoscillator}, the quantum Fourier transform (QFT) can be implemented with high efficiency on a hybrid system. This implementation rests on a single physical observation: phase-space rotation of a harmonic oscillator by an angle of $\frac{\pi}{2}$ enacts a continuous Fourier transform, exchanging the position and momentum quadratures (up to a phase),
\begin{equation}
  F = e^{-i\frac{\pi}{2}\hat{a}^{\dagger}\hat{a}} : \quad \hat{q} \rightarrow \hat{p}, \quad \hat{p} \rightarrow -\hat{q}.
  \label{eq:fourier-gate}
\end{equation}
The QFT is therefore obtained in three steps: transferring the qubit state to the oscillator, applying the Fourier gate, and transferring the resulting state back to the qubits. The cost of the continuous Fourier transform, therefore, is a single phase-space rotation gate on the oscillator. This rotation is independent of qubit register size and corresponds to an interval of free evolution, which may be executed straightforwardly via a phase shift on the classical control system, incurring minimal gate error.

The full sequence, shown in Fig.~\ref{fig:QFT Circuit}, begins with a local basis change $\hat{T}$ that maps the computational basis onto the basis $\ket{\phi_s}$, which is required for the state transfer unitary to work (see Sec. \ref{sec:ADDA theory}). The qubit state is then transferred to the oscillator, followed by a displacement $D(-\Delta/2)$ which centers the transferred state's grid points on the origin in position space. After the Fourier gate, the displacement $D(+\Delta'/2)$ is applied, where
\begin{equation}
  \Delta' = \frac{2\pi}{2^{n}\Delta},
  \label{eq:reciprocal-spacing}
\end{equation}
is the reciprocal spacing. The oscillator state is then transferred back onto the qubits and $\hat{T}^{\dagger}$ returns the result to the computational basis.

The unconditional displacement operator $D$ is realized using a conditional spin-dependent displacement with an ancillary qubit prepared in the appropriate spin eigenstate.

To improve the overall fidelity of the protocol, we need a set of $a$ ancilla qubits, prepared in $\ket{+}$ and prefixed to the data register $\ket{\psi}_Q$. These make the amplitude sequence periodic, so that the finite grid held by the oscillator approximates the infinite periodic comb that a discrete Fourier transform assumes; since the residual error from working at finite $a$ scales as $\mathcal{O}(2^{-a})$~\cite{qftwithoscillator}. We also need a single $Z$ gate on the least significant data qubit. With the grid centered on the origin, the oscillator produces a \emph{symmetric} Fourier transform, whose index runs over both positive and negative values. For an input $\ket{\psi}=\sum_{x}c_x\ket{\bm{\mathrm{x}}}$, this introduces an extra factor $(-1)^{x}$ on each amplitude relative to the standard QFT, which depends only on the least significant bit of $x$. The $Z$ gate applied before $\hat{T}$ removes this phase, without introducing additional ancilla qubits as Ref.~\cite{qftwithoscillator} did.
Finally, the circuit outputs
\begin{equation}
  (\UQFT\ket{\psi}) \otimes \ket{0}^{\otimes a}.
  \label{eq:qft-output}
\end{equation}

The advantage of this construction is its gate count. Because the state transfer protocol needs $O(n)$ gates and the Fourier transform itself is a single oscillator gate, this results in a total of only $\mathcal{O}(n)$ hybrid CV-DV operations for  the QFT of an $n$-qubit state, in contrast to the $\mathcal{O}(n^{2})$ two-qubit gates of the DV-only QFT.

\section{Hybrid Qubit-Oscillator Hardware with Trapped Ions}\label{sec:hardware}
\begin{figure}[h!]
    \centering
    \includegraphics[width=1.05\linewidth]{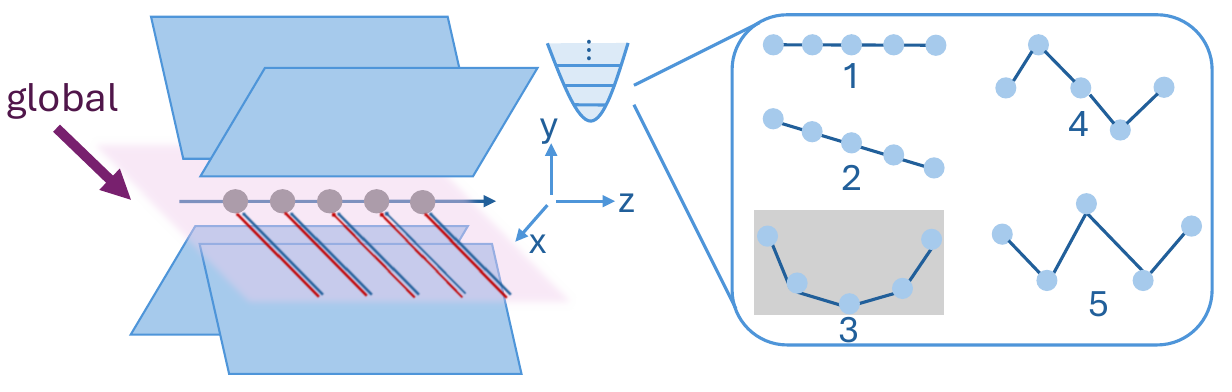}
    \caption{Experimental setup for the trapped-ion CV-DV hybrid quantum computing system.  - In the QFT experiment, we trap up to five ions and only use three and four of them. There are five modes along both the $x$ and $y$ directions. We select mode three along the $y$ axis as the oscillator needed for the protocol.}
    \label{fig:placeholder}
\end{figure}

In our trapped-ion CV-DV hybrid system, a chain of $^{171}\mathrm{Yb}^{+}$ ions is confined in a linear Paul trap. Each qubit is encoded in the hyperfine clock states of the $^{2}S_{1/2}$ manifold, with
\[
\lvert 0\rangle \equiv \lvert F=0,m_F=0\rangle,
\qquad
\lvert 1\rangle \equiv \lvert F=1,m_F=0\rangle.
\]
The oscillator is realized by one of the quantized collective motional modes of the ion chain, which arise from the combination of the trapping potential and the Coulomb interaction between the ions.

Individual coherent control is achieved through off-resonant Raman transitions driven by two counter-propagating beams from a 355-nm pulsed laser \cite{Hayes2010}. One beam illuminates the entire ion chain, while the other is split into individually focused beams and each goes into one channel of a multichannel acousto-optic modulator. This arrangement enables independent control of the phase, frequency, and amplitude of the Raman drive applied to each ion, allowing individually addressed single-qubit rotations, conditional displacements, and spin-dependent squeezing. Combined with the availability of spin-spin entangling gates, these operations provide an efficient universal gate set for the hybrid spin--oscillator processor\cite{Yukawa}. For efficiency, we also utilize the continuous Fourier gate, known as a free evolution gate.
Coherent rotations between the qubit states are driven by setting the frequency difference between the Raman beams to the qubit transition frequency. The conditional displacement and spin-dependent squeezing implementations are further discussed in the Supplementary.\\
Qubit readout is performed using state-dependent fluorescence manipulation and detection of a trapped hyperfine qubit. The motional CV state cannot be directly read out, so we employ two methods to use a qubit as a probe to gather information about the mode. First, we can obtain Fock state occupations by examining qubit dynamics under a red-sideband operation $\text{RSB}(t) = \exp(-i(\sigma^+a + \sigma^-a^\dagger)\Omega t/2)$ on an ancilla qubit prepared in $\ket{0}$~\cite{meekhof1996generation}. The probability that the qubit is measured in $\ket{1}$ can be modeled by the equation
\begin{equation}
    P_{\ket{1}}(t) =\sum_{m=1}^{\infty} A_m\sin^2(\sqrt{m}\Omega_{1}t/2)e^{-t / \gamma}
\end{equation}
where $\Omega_1$ is the Rabi frequency for Fock state 1, and $\gamma$ represents the decay constant for a motional mode. We perform an independent experiment to find $\Omega_1$ and $\gamma$. We then perform a fit to determine the mode occupation probabilities $A_m$, empirically choosing a maximum cutoff for $m$ and assuming $\Omega_m = \sqrt{m}\Omega_1$.
\begin{figure}[h!]
    \centering
    \includegraphics[width=0.95\linewidth]{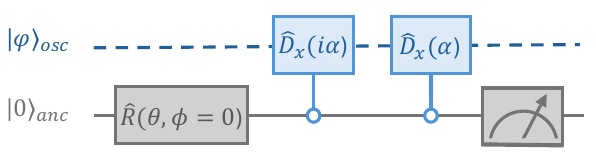}
    \caption{Circuit for Characteristic-Function Measurement.}
    \label{characteristic function}
\end{figure}
\\
The second method, illustrated in Fig.~\ref{characteristic function}, directly measures the characteristic function $\chi(\alpha) = \braket{D(\alpha)}$, which fully characterizes the motional quantum state~\cite{fluhmann2020direct}. We perform this measurement using an ancilla ion, with the joint system initially prepared in the state $\ket{\varphi}_{\mathrm{osc}}\ket{0}_{\mathrm{anc}}$, where the first and second kets denote the motional and ancilla qubit states, respectively. We apply a single-qubit rotation $R(\theta,\phi=0) = \exp(-i\sigma_x\theta/2)$ followed by a spin-dependent displacement gate $D_x(\alpha) = \exp[\sigma_x(\alpha a^\dagger - \alpha^* a)]$ and subsequently measure the ancilla qubit in the $Z$ basis. The expectation value $\braket{Z}_{\mathrm{anc}}$ is related to the characteristic function through
\begin{equation}
    \braket{Z}_{\mathrm{anc}} =
    \cos(\theta)\,\mathrm{Re}[\chi(2\alpha)]
    + \sin(\theta)\,\mathrm{Im}[\chi(2\alpha)].
\end{equation}
Setting $\theta=0$ and $\theta=\pi/2$ allows us to extract the real and imaginary parts of the characteristic function, respectively.

Experimentally, we access each point in phase space by applying two sequential spin-dependent displacement gates with motional phases of $0$ and $\pi/2$, corresponding to orthogonal directions in phase space. For each fixed duration of the phase-$\pi/2$ gate, we scan the duration of the phase-$0$ gate. Uniform increments in both gate durations yield a regular two-dimensional grid of calibrated displacement amplitudes.

\section{Method and Experimental Result}\label{sec:ADDA exp}
\begin{figure*}[!t]
    \centering
    \includegraphics[width=\linewidth]{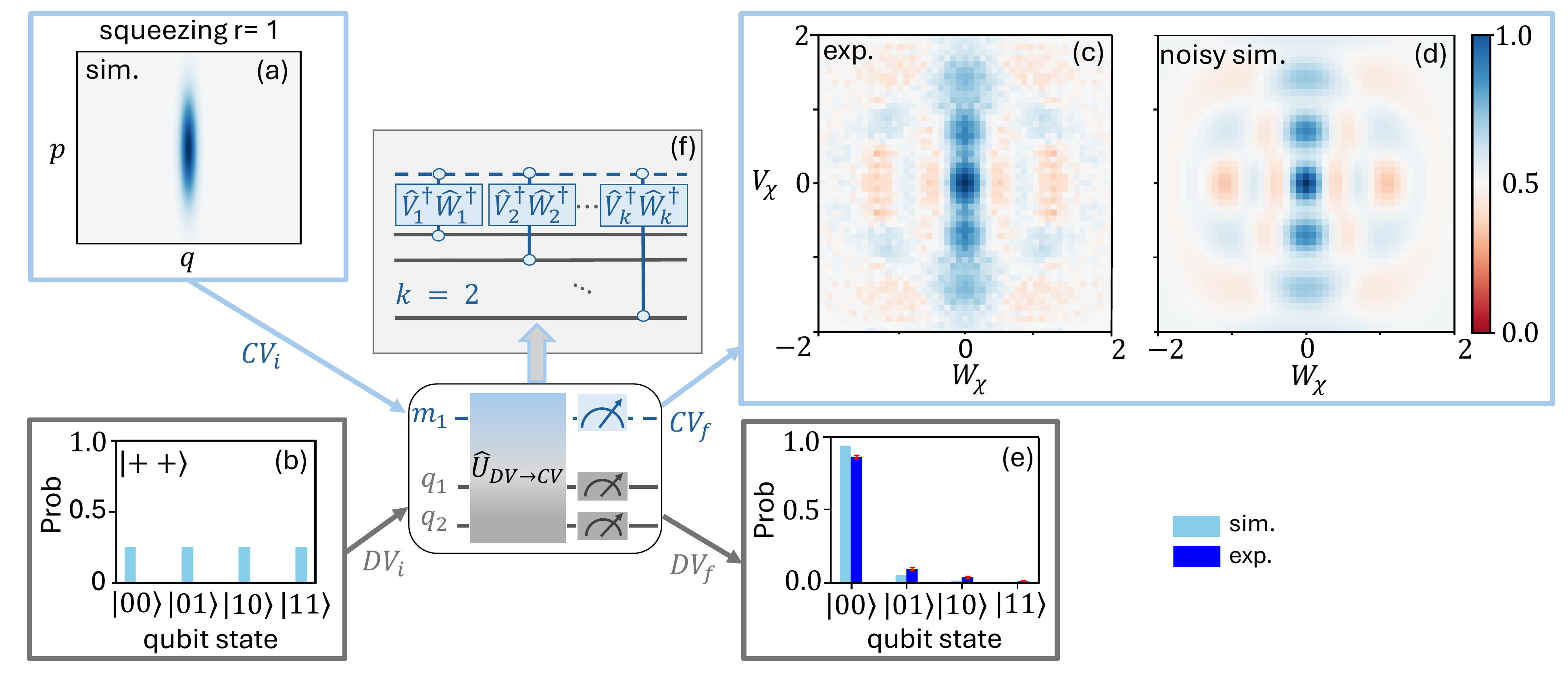}
    \caption{2-qubit DV to CV transfer protocol. (a) Depiction of the initial squeezed vacuum state with $r = 1$. (b) Representation of the initial DV state, prepared in $|++\rangle$, as measured in the $Z$ basis. (c) Experimentally measured characteristic-function for the final CV state, which is read out by implementing the direct characteristic function tomography described in Section ~\ref{sec:hardware}. (d) Noisy simulation of the characteristic-function for the final CV state, accounting for limited motional coherence time. (e) Experimentally measured DV state after the transfer. (f) Explicit circuit for the DV-to-CV unitary operation. }
    \label{fig:2QDVtoCV}
\end{figure*}

\begin{figure*}[!t]
    \centering
    \includegraphics[width=\linewidth]{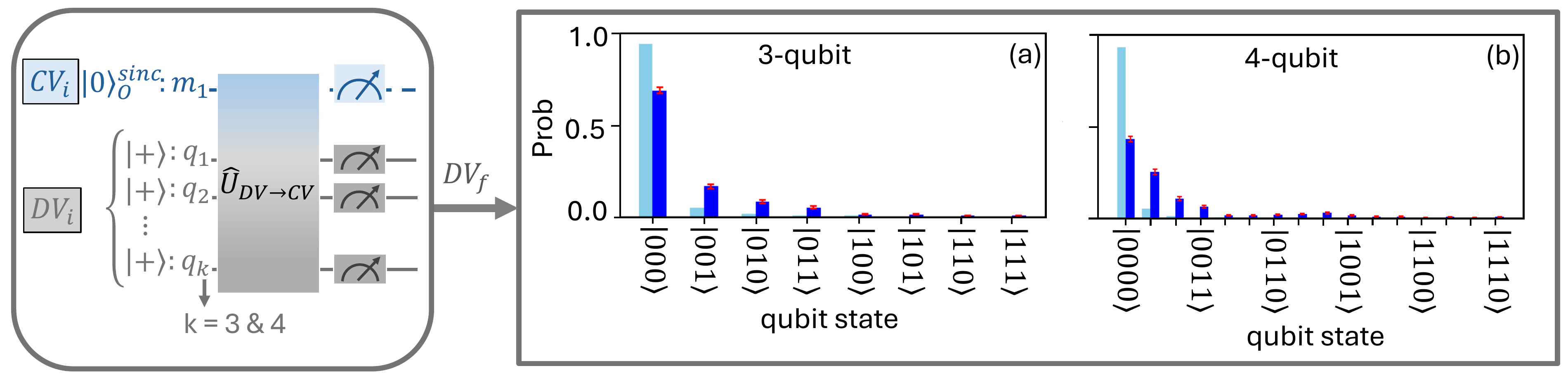}
    \caption{Multi-qubit DV to CV transfer protocol. The final measured DV state after (a) 3-qubit and (b) 4-qubit transfer with the initial DV state $\ket{+ + +}$ and $\ket{+ + + +}$, respectively.}
    \label{fig:34QDVtoCV}
\end{figure*}
\subsection{Evaluation of Experimental Performance}
For all primitives demonstrated below, we assess the experimental performance by quantifying the agreement between the measured and simulated DV populations using the  fidelity for diagonal density matrices
\[
F_{\mathrm{DV}}=\left(\sum_s\sqrt{p_s q_s}\right)^2,
\]
where \(p_s\) and \(q_s\) are the normalized experimental and simulated populations of the computational-basis state \(\lvert s\rangle\), respectively. We refer to this quantity as DV population overlap to gauge the quality of the experimental operations, and contrast it with the overall fidelity of the algorithm, which may be further limited by parameter choices or sampling errors that necessarily arise from using a finite number of qubits.\\
We estimate statistical uncertainties in \(F_{\mathrm{DV}}\) using a multinomial bootstrap method. For each circuit, we generate 10,000 samples of 1,000 shots each by drawing from a multinomial distribution parameterized by the measured DV populations. We recalculate \(F_{\mathrm{DV}}\) for each sample while keeping the simulated target populations fixed. The reported error bars represent one standard deviation of the resulting fidelity distribution and account for finite-shot fluctuations and correlations among the measured populations.
\begin{figure*}[!t]
    \centering
    \includegraphics[width=\linewidth]{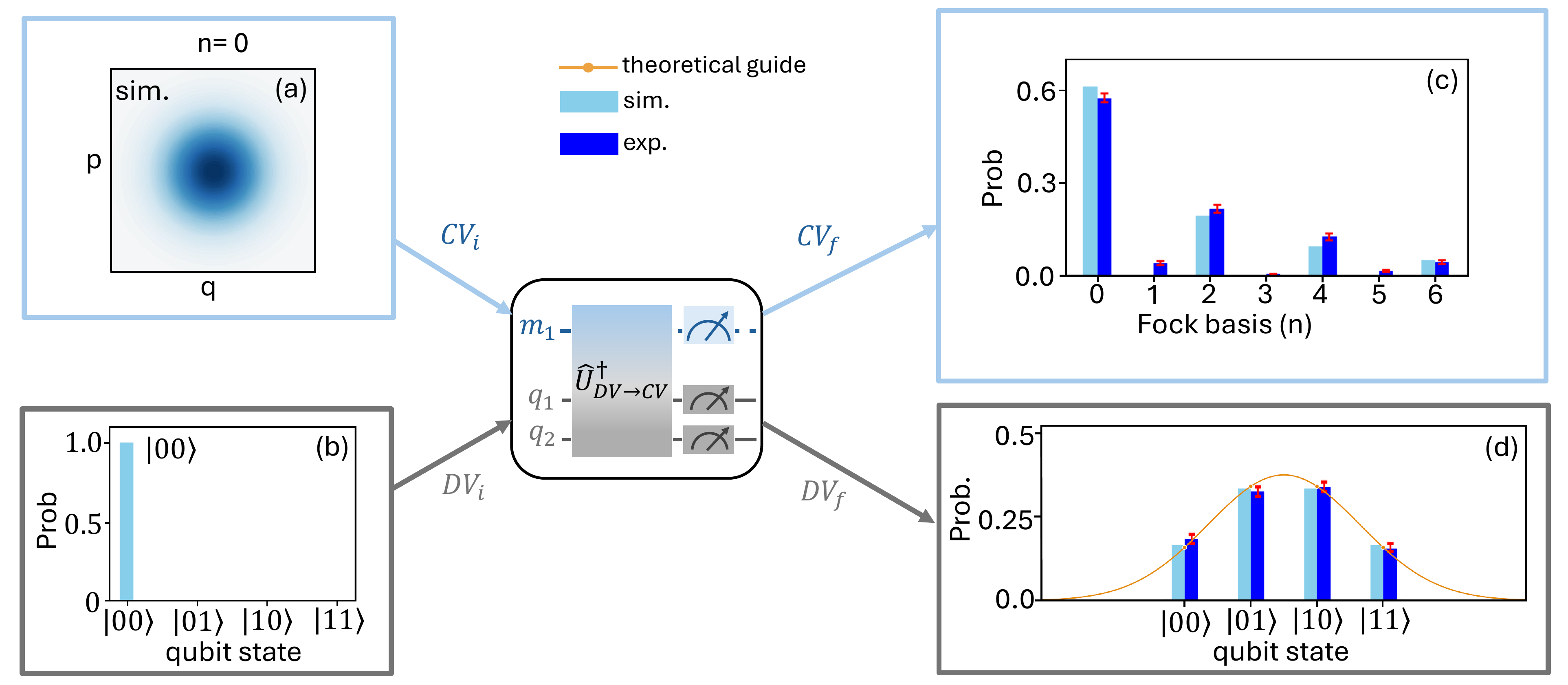}
    \caption{2-qubit CV to DV transfer. (a)  Depiction of initial CV state. (b) Representation of initial DV state, prepared in $\ket{00}$, as measured in the $Z$-basis. (c) Fock-state distribution of the oscillator after CV-to-DV transfer. Dark blue bars show the measured populations, and light blue bars show the theoretical distribution of a squeezed vacuum state with squeezing parameter $r=1.08$. (d) The final DV state measured in the $Z$-basis. The experimental data is displayed alongside the ideal simulation of the circuit and the Gaussian distribution of the transferred CV state is outlined in orange.}
    \label{fig:2QCVtoDV}
\end{figure*}

\begin{figure*}[!t]
    \centering
    \includegraphics[width=\linewidth]{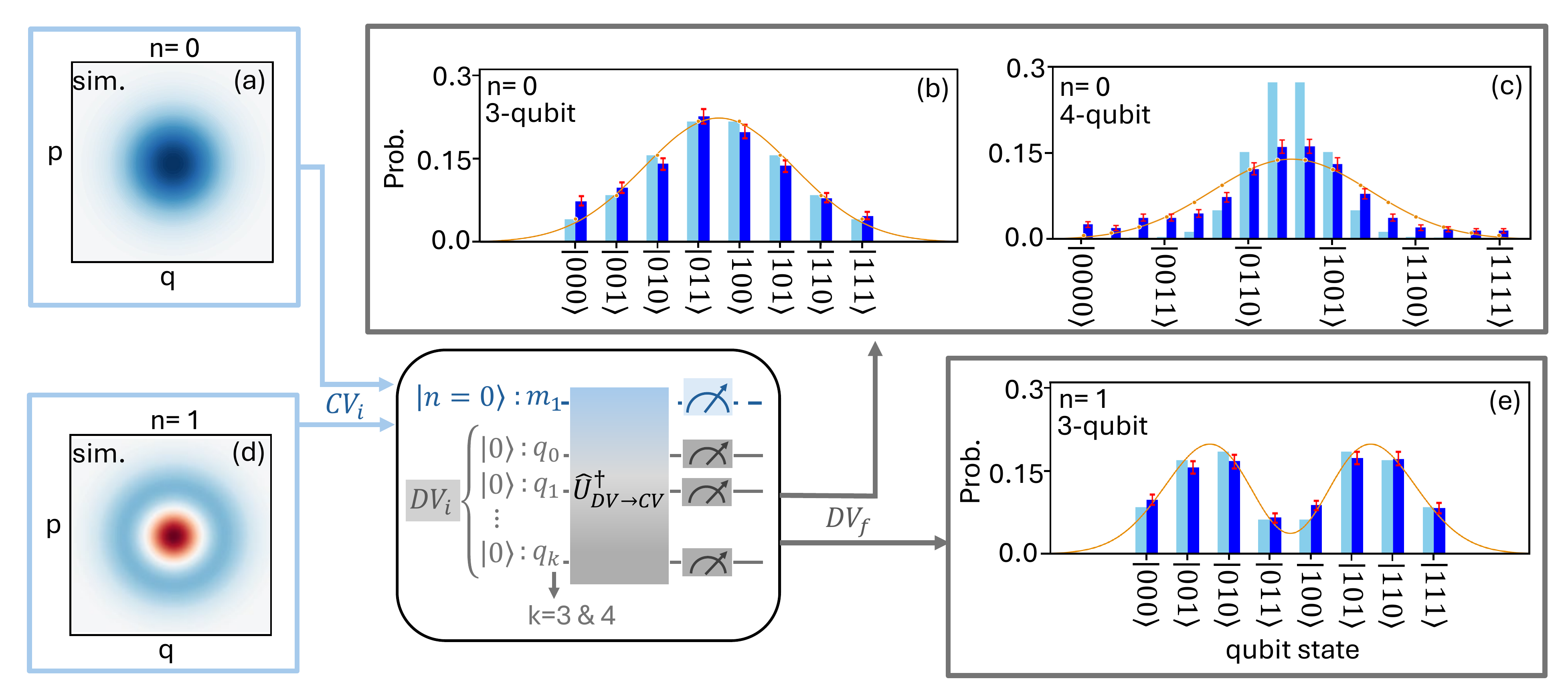}
    \caption{3- and 4-qubit CV to DV transfer. Representation of the initial CV states used in these examples, (a) $\ket{n=0}$ and (d) $
    \ket{n=1}$. (b,c,e) Representation of resulting DV state as measured in the $Z$-basis for various qubit numbers and initial states. Dark blue bars show the experimental data, light blue bars show the simulated output of the implemented transfer circuit, and orange curves represent the position probability distributions of the input CV states.Each plot is labeled with the number of qubits used and the initial CV state chosen for transfer. Note: (c) The orange markers represent the ideal reference distribution calculated at $\Delta=0.26$, and the orange curve is a Gaussian fit to this distribution. The reported population overlap of $97.7\%\pm0.5\%$ is calculated between the experimental populations and the reference distribution at $\Delta=0.26$.}
    \label{fig:34QCVtoDV}
\end{figure*}
\subsection{DV-to-CV Transfer} \label{sec:expDVtoCV}
For all DV-to-CV transfer experiments, the oscillator is initialized in a squeezed vacuum state with squeezing parameter $r=1$. The grid spacing is fixed at $\Delta=2$. As $\Delta$ approaches 2, both the simulated oscillator
purity and qubit reset probability begin to saturate, see Supplementary. Further increasing $\Delta$ yields diminishing improvements while requiring larger displacement amplitudes, which increase susceptibility to experimental errors.
We experimentally demonstrate DV-to-CV transfer using two-, three-, and four-qubit registers. The initial CV state is prepared in two steps. First, the mode is cooled to the ground state ($\ket{n=0}$) using a combination of laser cooling and resolved sideband cooling. Second, the CV state is squeezed with a pair of noncommuting spin-dependent forces as in Ref.~\cite{buazuavan2026squeezing}. See Supplementary for further state preparation details. The transfer is then achieved by applying $U_{DV\rightarrow CV}$, shown in Eq.~\ref{eq:da-sequence}.
\\
The experimental configuration and results for the two-qubit case are presented in Figure~\ref{fig:2QDVtoCV}. As an example, we choose to transfer the spin-encoded state $\ket{++}$ to the oscillator, and the resulting CV state is characterized using the direct characteristic-function tomography protocol described in Sec.~\ref{sec:hardware}.
In Figure ~\ref{fig:2QDVtoCV}, we compare the experimental result in (c) to a simulation in (d), which includes the effects of finite motional coherence. The measured characteristic function agrees well with this noisy simulation. A further comparison to the ideal characteristic function and the corresponding Wigner function simulations is shown in the Supplementary. We also measure the final populations of the DV-state to assess how closely the spin register returns to its intended reset state, Figure~\ref{fig:2QDVtoCV} (e). The overlap of the DV population between the experimental result and the ideal simulation is $98.1\% \pm 0.4\%$.
\\
We transfer state $\ket{+}^{\otimes N}$ for $N=3$ and $4$ qubits. Because full characteristic-function tomography requires substantial experimental time, higher-qubit transfers are assessed using the residual DV-state populations. These measurements quantify qubit reset after the transfer and hence provide an indirect check of spin--motion disentanglement. Figures~\ref{fig:34QDVtoCV}(a) and (b) show the results for the three- and four-qubit transfers, with corresponding DV population overlaps of $87.5\% \pm 1.0\%$ and $65.0\% \pm 1.5\%$ with their corresponding ideal distributions, respectively.\\
At fixed grid spacing, the total displacement required by the protocol grows rapidly with the size of the qubit register. The resulting motional excitation can compromise the validity of the Lamb--Dicke approximation and increase gate errors. In the four-qubit case, Fock states with phonon numbers $>80$ account for almost $30\%$ of the oscillator population. Larger registers also require longer circuit durations, increasing sensitivity to decoherence. These effects can contribute to the observed rapid decline in the overlap of the DV population as the number of qubits increases.

\begin{figure*}[!t]
    \centering
    \includegraphics[width=\linewidth]{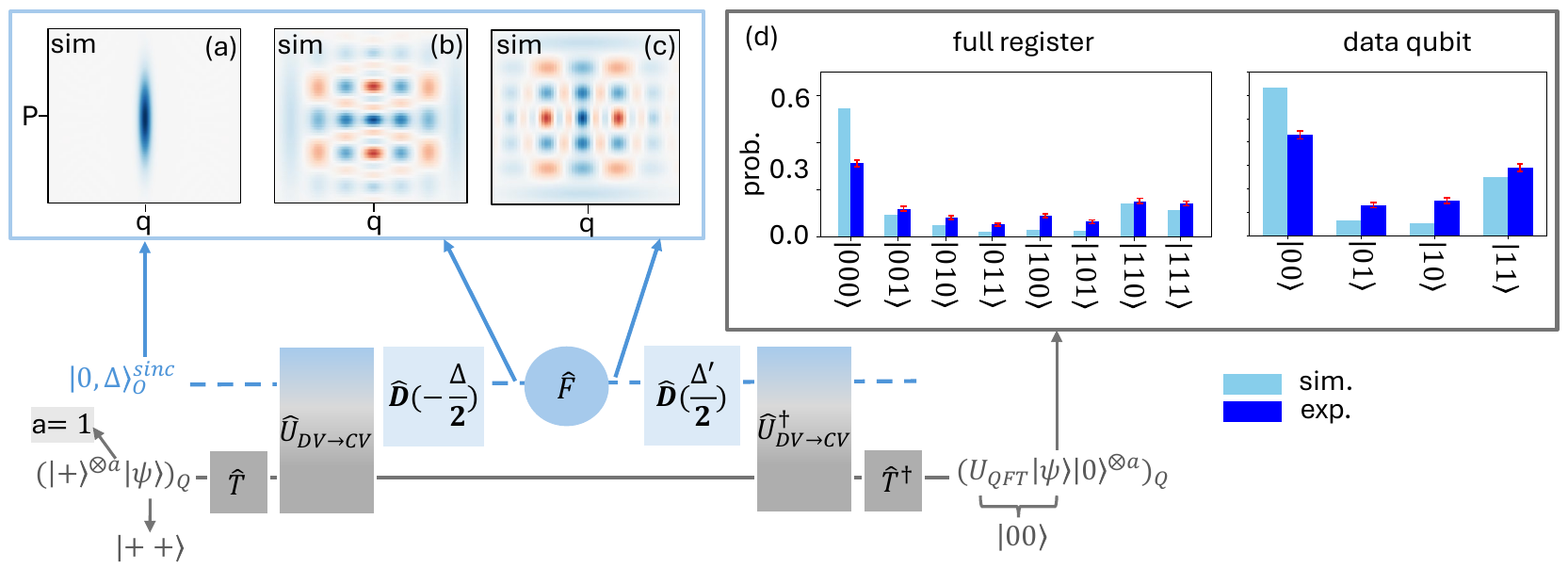}
    \caption{Protocol for the CV–DV quantum Fourier transform. The basis transformation $T$ is followed by DV-to-CV conversion and displacement onto a position grid with spacing $\Delta$, the oscillator Fourier-transform gate $F$, the inverse displacement and CV-to-DV conversion. The final transformation $T^\dagger$ returns the DV output to the computational basis. (a–c) Simulation for the Wigner functions of the oscillator at initialization, immediately before and after $F$, respectively. (d) Simulated and experimentally measured final DV populations following the QFT circuit for the initial data qubit state $|++\rangle$ showing both the full register and the data qubits only. Results for other input states are shown in Fig.~\ref{fig:QFT Circuit1}.}
    \label{fig:QFT Circuit}
\end{figure*}

\subsection{CV-to-DV Transfer}
The CV-to-DV transfer is implemented by reversing the DV-to-CV protocol, applying $U_{DV\rightarrow CV}^{\dagger}$ followed by $\hat{T^{\dagger}}$. We apply the transfer to two example Fock states. The Fock state $\ket{n=0}$ is prepared by sideband cooling as in Sec.~\ref{sec:expDVtoCV}. To prepare $\ket{n=1}$, we subsequently apply a microwave $\pi$ pulse followed by a red-sideband $\pi$ pulse.
\\
We determine the optimal grid spacing $\Delta$ for each oscillator input state and qubit register size by minimizing the simulated transfer error $\epsilon$, see Supplementary. The
experimental grid spacing is chosen based on this
optimization, subject to hardware limitations.
\\
For the two-qubit configuration, shown in Fig.~\ref{fig:2QCVtoDV}, we transfer the oscillator vacuum state $\ket{n=0}$ to the DV register. The final measured DV populations exhibit an approximately Gaussian profile and have a population overlap of $99.9\% \pm 0.1\%$ with the ideal simulated output, see Fig.~\ref{fig:2QCVtoDV}(d). To characterize the oscillator reset, we also measure the residual phonon-number distribution, shown in  Fig.~\ref{fig:2QCVtoDV}(c). For reference, we also show that the CV state closely approximates a squeezed vacuum state with an analytically predicted squeezing parameter of $r=\ln\left(\frac{1.12}{\Delta/2}\right)\approx 1.08$.
\\
For the three-qubit configuration, we transfer the oscillator Fock states $\ket{n=0}$ and $\ket{n=1}$ to the DV register, as shown in Figs.~\ref{fig:34QCVtoDV}(b) and ~\ref{fig:34QCVtoDV}(e), respectively. The corresponding DV population overlaps with the ideal simulated outputs are $99.3\% \pm 0.3\%$ and $99.6\% \pm 0.2\%$.
\\
For the four-qubit configuration, we transfer $\ket{n=0}$ to the DV register. At the theoretically optimized spacing $\Delta=0.26$, the required conditional displacements can produce substantial motional excitation, challenging the Lamb–Dicke approximation and increasing implementation errors. We therefore scanned several values of $\Delta$ experimentally and selected $\Delta=0.58$, which yielded a population overlap of $97.7\% \pm 0.5\%$ with the ideal reference output calculated at $\Delta=0.26$, as shown in Fig.~\ref{fig:34QCVtoDV}(c). A finer experimental scan may further improve agreement with this reference distribution.
\\
Theoretically, increasing the number of qubits expands the sampled position range and reduces finite-register truncation errors at fixed grid spacing $\Delta$ which allows the register to represent the input CV information more faithfully. Experimentally, accumulated implementation errors can offset this theoretical improvement. The achievable CV-to-DV transfer fidelity therefore reflects a balance between reduced representation error and increased implementation error. It may initially improve with qubit number and subsequently decline when the accumulated experimental errors outweigh the theoretical benefit. The optimal register size consequently depends on the error characteristics of the device. See Section~\ref{sec:Discussion} for further discussion.

\section{Hardware-efficient QFT}\label{sec:QFT}
\begin{figure}[!t]
    \centering
    \includegraphics[width=\linewidth]{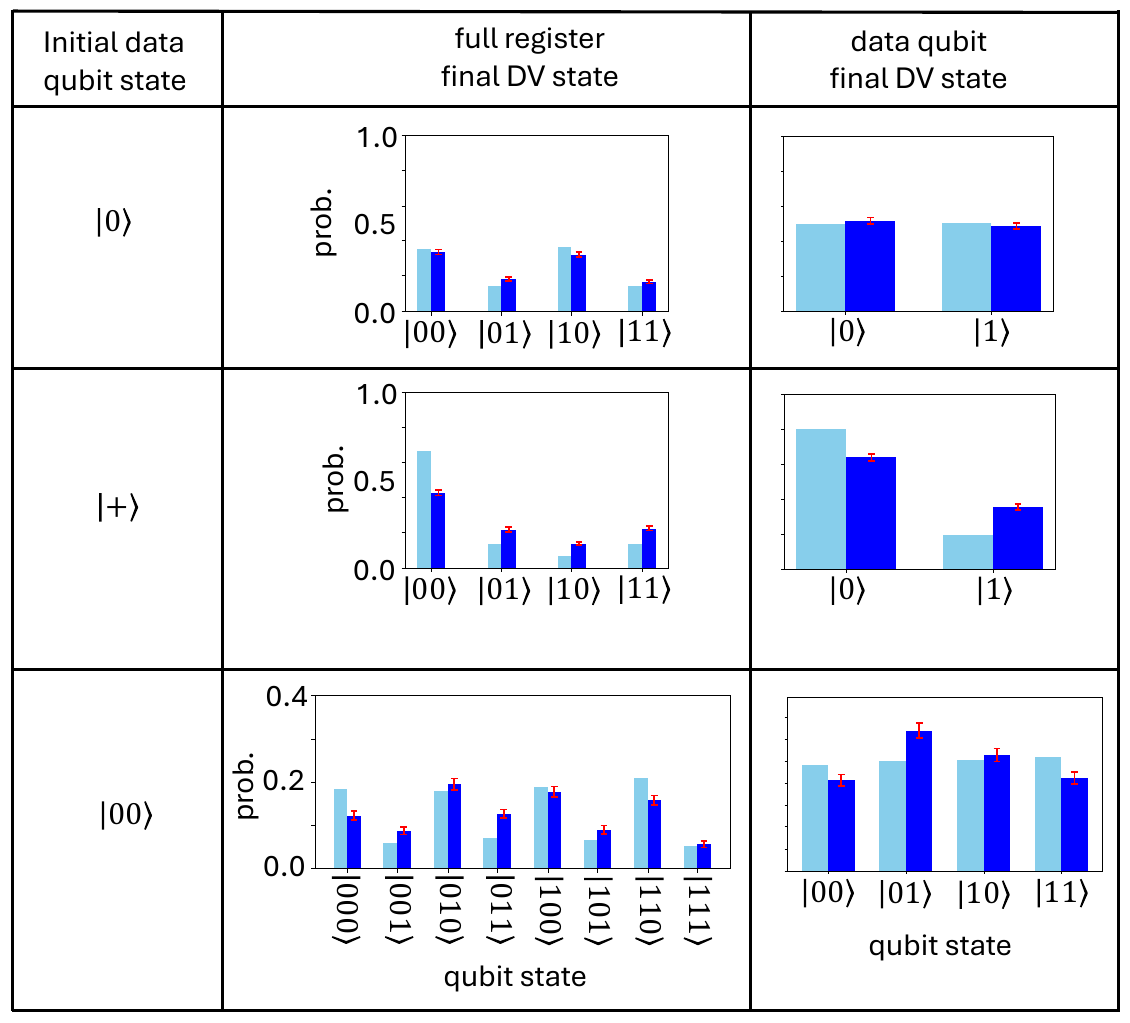}
    \caption{Table showing the results of the QFT for different initial data qubit states. The resulting DV state is shown for the full register and the data qubit, or qubits, only.}
    \label{fig:QFT Circuit1}
\end{figure}
We demonstrate the hybrid CV-DV QFT on one- and two-qubit data registers using a single ancillary qubit initialized in $\lvert+\rangle$. The input register is ordered with the ancilla first, followed by the data qubits. We perform the transform on input states $\lvert0\rangle$ and $\lvert+\rangle$ for the one-qubit register, and $\lvert00\rangle$ and $\lvert++\rangle$ for the two-qubit register. In all cases, the motional mode is initially prepared in a squeezed vacuum state with $r=1$.

Figure \ref{fig:QFT Circuit} illustrates the protocol for the data input $\lvert++\rangle$. Ideally, the QFT transforms the data register to $\lvert00\rangle$, while the ancillary qubit is disentangled and reset to $\lvert0\rangle$, yielding the full-register output $\lvert000\rangle$.
Theoretically, the simulated population overlaps with the ideal targets saturate at approximately $65\%$ for the full register, and $80\%$ for the reduced data register with $\Delta\rightarrow 2$. Experimentally, the finite motional coherence time and the Lamb--Dicke condition constrain the displacement sequence. We therefore choose $\Delta=0.8862$, which minimizes the sum of displacement magnitudes for this three-qubit circuit. The experimental full-register populations have overlaps of $85.9\% \pm 1.1\%$ with a reference simulation at $\Delta=1.5$ and $92.8\% \pm 0.8\%$ with the simulation at the implemented value, $\Delta=0.8862$. After tracing out the ancilla, the corresponding data-register population overlaps are $88.3\% \pm 1.0\%$ and $94.3\% \pm 0.7\%$, respectively.

The table in Fig.~\ref{fig:QFT Circuit1} summarizes the results for the data inputs $\lvert0\rangle$, $\lvert+\rangle$, and $\lvert00\rangle$, implemented with $\Delta=1.5$, $2$, and $1$, respectively. For the one-qubit inputs $\lvert0\rangle$ and $\lvert+\rangle$, comparison with simulations at the corresponding experimental parameters yields full-register population overlaps of $99.5\% \pm 0.2\%$ and $94.1\% \pm 0.8\%$. After tracing out the ancilla, the data-register population overlaps are $99.9\% \pm 0.1\%$ and $96.7\% \pm 0.6\%$, respectively.

For the two-qubit input $\lvert00\rangle$, the full-register population overlaps with the reference simulation at $\Delta=1.5$ and the simulation at the implemented value, $\Delta=1$, both round to $97.7\% \pm 0.5\%$. The corresponding reduced data-register population overlaps both round to $99.2\% \pm 0.3\%$.

\section{Discussion}\label{sec:Discussion}

We have demonstrated bidirectional state transfer between up to four qubits and one motional mode of a trapped-ion processor. For CV-to-DV transfer of the oscillator vacuum state, the DV population overlap with ideal classical simulation is $99.9\%$ for two qubits and $97.7\%$ for four qubits. For DV-to-CV transfer, the DV population overlap decreases from $98.1\%$ for two qubits to $65.0\%$ for four qubits. Combining both transfer directions with a single phase-space rotation of the oscillator implements the QFT. For a two-qubit input $\lvert++\rangle$, the output population overlap with ideal classical simulation is $94.3\%$.

Increasing the number of qubits improves the CV-to-DV transfer fidelity in theory because of the larger effective Hilbert-space available for representing the CV state, but it also requires larger displacements that limit this improvement in practice. The magnitude of the binary-weighted spin-dependent displacements scales as $\Delta 2^{j-1}$ for qubit $j$. For fixed $\Delta$, the largest displacement therefore grows exponentially with the number of qubits. The mean phonon occupation increases as $\bar{n} \propto |\alpha|^2$, i.e. the phonon occupation of the largest displacement scales as $4^{j-1}$. At sufficiently large excitation, the condition for the Lamb--Dicke regime, where
\[
\eta\sqrt{2\bar{n}+1} \ll 1,
\]
is no longer well satisfied and higher-order motional couplings are no longer negligible. As a result, the implemented $\hat{W}_j$ and $\hat{V}_j$ operations can deviate from the ideal conditional displacements. This explains why our experimental fidelity is lower for experiments with more qubits. The same issue arises for DV-to-CV state transfer.

For the hybrid QFT protocol, the accuracy is set by the number of ancilla qubits $a$. Prefixing $a$ ancillas with $\lvert+\rangle^{\otimes a}$ repeats the data coefficients over $2^{a}$ periods. This periodicity allows the oscillator free evolution to reproduce the discrete Fourier transform. The fidelity increases as $1-\mathcal{O}(2^{-a})$~\cite{qftwithoscillator}, at the cost of one additional conditional displacement pair for each ancilla.

Therefore, the required phase-space displacements also determine how many ancillas can be used. Each ancilla halves the algorithmic error. However, each ancilla also doubles the largest conditional displacement and the circuit duration, both of which scale as $\Delta 2^{n}$. The useful range of $a$ on a given device is therefore fixed by the experimental limitations on large displacement values.

A potential route to mitigating this problem is to distribute the DV information across multiple bosonic modes. For example, the multimode state-transfer protocol proposed in Ref.~\cite{Bierman2026} partitions $n$ qubits among $m$ qumodes, such that each mode encodes only $n/m$ qubits. The maximum displacement required for each oscillator is then reduced from order $2^n$ to order $2^{n/m}$. The protocol also reduces the state-transfer runtime from $\mathcal{O}(2^n)$ to $\mathcal{O}(2^{n/m})$. This multimode route can also be used for the QFT, as the QFT can be performed on each mode separately for the $n/m$ qubits~\cite{Bierman2026}. Our normal motional modes are collective excitations of the whole ion chain with a high degree of connectivity to the qubit register, making trapped-ion hardware a favorable setting for this multi-mode strategy.

\begin{acknowledgments}
This work is supported by a collaboration between the U.S. Department of Energy (DOE) and other agencies. NML, XL, and AT acknowledge support by the DOE, Office of Science, National Quantum Information Science Research Centers, Quantum Systems Accelerator  (DE-AC02-05CH11231). Additional funding by the National Science Foundation (NSF) via the QLCI on Robust Quantum Simulation Award (OSI-2553574), and Software-Tailored Architecture for Quantum Co-Design (STAQ) Award (PHY-2325080) is acknowledged.
 SM, JB, HZ and YL acknowledge the support from the U.S. Department of Energy (DOE), Office of Science, Office of Advanced Scientific Computing Research (ASCR), under Award Number DE-SC0025384, and the National Science Foundation (NSF) under grants OSI-2531350, PHY-2325080, and OMA-2120757.
\end{acknowledgments}
\bibliography{references}

\end{document}

\title{Supplemental Information}

\maketitle

\section{Experimental Details}
\subsection{State initialization}
For a chain of $N$ ions, the coupled motion gives rise to $3N$ normal modes, with $N$ modes associated with each of the three spatial directions. In our experiment, we exclusively utilize the central transverse motional mode along the $y$-axis as the continuous-variable (CV) degree of freedom. We use a five-ion chain for four-qubit DV-to-CV and CV-to-DV transfer and a three-ion chain for all other measurements. \\
At the beginning of each experimental sequence, we initialize our quantum state to $\ket{0}_{\text{qubit}}^{\otimes N}\ket{0}_{\text{mode}}$.  This process starts by Doppler cooling the ions, cooling the motional modes to the Doppler limit. We then perform resolved sideband cooling on both sets of radial modes by repeated phonon subtraction operations. At the end of this process, each radial mode ends up near the vacuum state, with $\bar{n}\approx 0.03$. All ions are then prepared in the $\ket{0}$ state through optical pumping.

\subsection{Conditional displacement gate implementation}
Conditional displacements are implemented by driving the red and blue sidebands with a bichromatic Raman laser pulse detuned from the qubit transition by $-\omega_m$ and $+\omega_m$, respectively, where $\omega_m$ is the motional frequency. For ion $j$ and motional mode $m$, the resulting spin--phonon operation is
\begin{equation}
    \label{eq:cv-gate}
    \mathrm{CV}_{j}(\theta,\phi)
    =
    \exp\!\left[
        -\frac{i\theta}{2}\sigma_y^{(j)}
        \left(
            e^{i\phi}a_m
            +
            e^{-i\phi}a_m^\dagger
        \right)
    \right].
\end{equation}
To implement the CV-to-DV and DV-to-CV transfer operators, we choose the interaction angle $\theta$ to match the displacement required by $\hat W_j^\dagger$ and $\hat V_j^\dagger$. Here $n$ is the number of qubits in the register, $\Delta$ is the grid spacing, and we write $a=a_m$ for the selected mode. For $\hat W_j^\dagger$, we set $\phi=-\pi/2$ and use the $\sigma_x$ spin axis, related to that in Eq.~\eqref{eq:cv-gate} by $R_z(-\pi/2)\sigma_y R_z(\pi/2)=\sigma_x$. For $\hat V_j^\dagger$, we set $\phi=0$ and use $\sigma_y$. The corresponding interaction angles are
\begin{equation}
    \theta_j^{(W)}(\Delta)
    =
    \frac{\epsilon_j \Delta 2^{j-1}}{\sqrt{2}},
    \qquad
    \epsilon_j
    =
    \begin{cases}
    +1, & j<n,\\
    -1, & j=n.
    \end{cases}
\end{equation}

\begin{equation}
    \theta_j^{(V)}(\Delta)
    =
    \frac{\pi}{2^{j-1}\Delta\sqrt{2}}.
\end{equation}

\subsection{Squeezed vacuum state preparation}
Squeezed vacuum states for the DV-to-CV protocol were prepared after state initialization by applying an effective spin-dependent squeezing Hamiltonian using the method described in \cite{buazuavan2026squeezing}.  In this method, two simultaneous detuned spin-dependent forces (SDFs) are applied to the ion, one at detuning $\delta_x=\delta$ and the other at $\delta_y=-\delta$. For each force, we use the convention $H_\mu/\hbar=(\Omega/2)\sigma_\mu(a e^{-i(\delta_\mu t+\phi_\mu)}+a^\dagger e^{i(\delta_\mu t+\phi_\mu)})$, where $\mu=x,y$. The two spin operators do not commute. For constant amplitudes and stroboscopic times $t=2\pi K/\delta$, where $K$ is the number of cycles, the first-order Magnus term vanishes. For $\phi_x+\phi_y=-\pi/2$, this leaves an effective Hamiltonian
\begin{equation}
    \frac{H_{\text{eff}}}{\hbar} = \frac{\Omega^2}{2\delta}(a^2 + a^{\dagger 2})\sigma_z + O\!\left(\frac{\Omega^3}{\delta^2}\right).
\end{equation}
The ratio $\Omega/\delta$ is chosen to be small enough that higher-order terms are small compared to the leading-order squeezing interaction.  Additionally, the pulse is ramped slowly to avoid carrier excitation.  Parameters (see Table \ref{tab:sq params}) were empirically chosen to suppress higher-order terms and to avoid off-resonant driving of spectator modes.

\begin{table}[h]
    \centering
    \begin{tabular}{|c|c|c|c|c|} \hline
        {\bf Num. ions} & {\bf Num. cycles} & {\bf Detuning} & {\bf Sideband Rabi freq.} & {\bf Ramp time}\\\hline
        3 &  10 & $20\,\mathrm{kHz}$ & $2.86\,\mathrm{kHz}$ & $200\,\mu\mathrm{s}$\\
        \hline
        5 & 16 & $10\,\mathrm{kHz}$ & $1.91\,\mathrm{kHz}$ & $800\,\mu\mathrm{s}$\\
        \hline
    \end{tabular}
    \caption{Parameters for spin-dependent squeezing using the method outlined in \cite{buazuavan2026squeezing}. The detuning and sideband Rabi frequency are given as $\delta/(2\pi)$ and $\Omega/(2\pi)$, respectively. The ramp time is the combined duration of the rise and fall.}
    \label{tab:sq params}
\end{table}

\subsection{Characteristic function measurement}
We can also use the ion as a probe to read out the characteristic function $\chi(\alpha) = \braket{D(\alpha)}$, which encodes the entirety of the mode's quantum state~\cite{fluhmann2020direct}. We perform this readout with an ancilla ion, starting in the state $\ket{0}_{\mathrm{anc}}\ket{\varphi}_{\mathrm{osc}}$, where the first ket indicates the ancilla qubit state and the second indicates the mode state. After applying the single-qubit rotation $R(\theta,\phi=0) = \exp(-i\sigma_x \theta/2)$ and two conditional displacement gates $D_x(i\alpha_{\mathrm{I}})$ and $D_x(\alpha_{\mathrm{R}})$, where $\alpha=\alpha_{\mathrm{R}}+i\alpha_{\mathrm{I}}$ with real $\alpha_{\mathrm{R}},\alpha_{\mathrm{I}}$ and $D_x(\alpha)=\exp[\sigma_x(\alpha a^\dagger-\alpha^*a)]$, we measure the qubit in the $Z$ basis. The two spin components are displaced by $\pm\alpha$, so the expectation value $\braket{Z}_{\mathrm{anc}}$ is related to the characteristic function by
\begin{equation}
    \braket{Z}_{\mathrm{anc}} = \cos(\theta)\operatorname{Re}[\chi(2\alpha)] + \sin(\theta)\operatorname{Im}[\chi(2\alpha)].
\end{equation}
By choosing $\theta=0$ ($\pi/2$), we can obtain the real (imaginary) part of the characteristic function.
\begin{figure}[h!]
    \centering
    \includegraphics[width=0.5\linewidth]{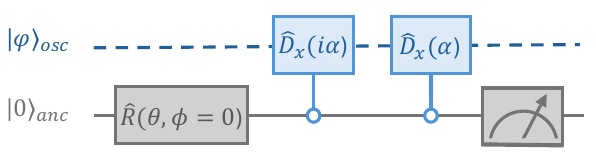}
    \caption{Circuit for measuring the characteristic function of the oscillator mode. For $\theta=0$, $\braket{Z}_{\mathrm{anc}} = \operatorname{Re}[\chi(2\alpha)]$, and for $\theta=\pi/2$, $\braket{Z}_{\mathrm{anc}} = \operatorname{Im}[\chi(2\alpha)]$.}
    \label{fig:placeholder}
\end{figure}
\begin{figure}[!t]
  \centering
  \includegraphics[width=0.4\linewidth]{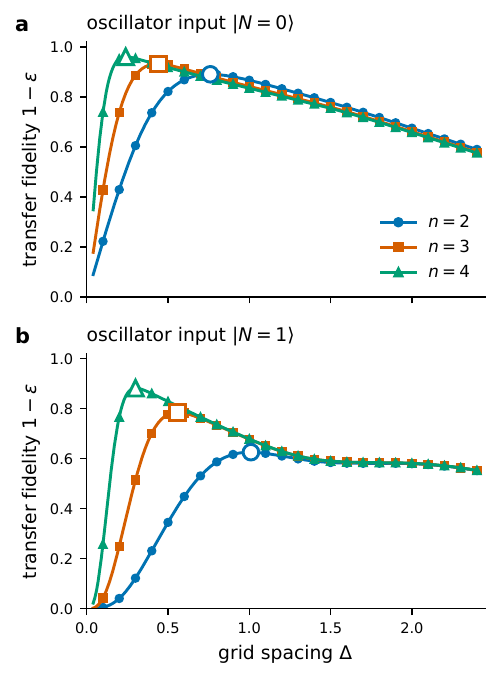}
  \caption{\textbf{Choice of $\Delta$ for CV-to-DV conversion.} Reference-state probability $1-\epsilon$ of Eq.~\eqref{eq:eps-def} against the grid spacing $\Delta$, for oscillator inputs (a)~$\lvert 0\rangle_O$ and (b)~$\lvert 1\rangle_O$, at qubit register sizes $n=2$ to $4$.}
  \label{fig:lambda-choice}
\end{figure}
\begin{figure}[!t]
  \centering
  \includegraphics[width=0.4\linewidth]{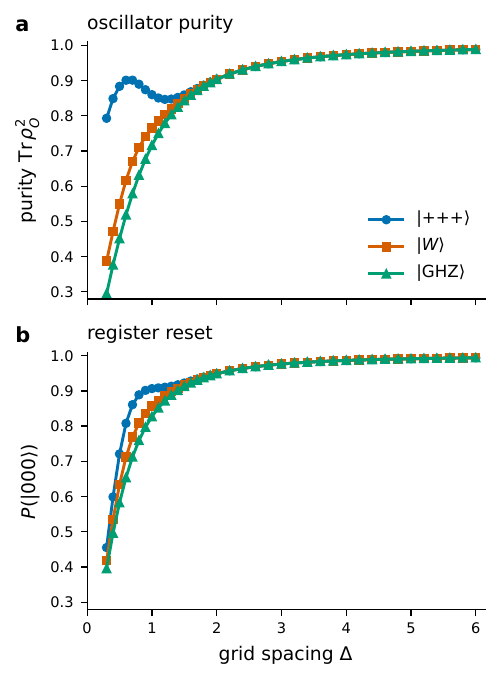}
  \caption{\textbf{Choice of $\Delta$ for DV-to-CV conversion.} (a)~Oscillator purity and (b)~qubit register reset probability against the grid spacing $\Delta$, for the three-qubit inputs $\lvert{+}{+}{+}\rangle$, $\lvert W\rangle$ and $\lvert GHZ\rangle$ at $r=1$.}
  \label{fig:purity-da}
\end{figure}
The noisy simulation of the characteristic function readout was performed using the QuTiP package~\cite{lambert2026qutip} with a dephasing Lindblad jump operator $\sqrt{\Gamma}a^\dagger a$ with $\Gamma = 2\pi \times 23.8\,\mathrm{Hz}$. Imperfect cooling to the ground state and motional heating were assumed to be negligible and were not considered as noise sources.

\subsection{Choice of the transfer grid spacing}
\label{sec:lambda-choice}
The grid spacing $\Delta$ is the only free parameter of the transfer sequence. The register samples the oscillator wavefunction at the $2^{n}$ points, so $\Delta$ must be fine enough to resolve the structure of $\psi(q)$, while the sampling window $\Delta(2^{n}-1)$ must be wide enough, since any part of $\psi$ falling outside the window is never sampled. An optimum exists for each register size~\cite{hastrup_universal_2022}.

For CV-to-DV conversion, we fix $\Delta$ by minimizing the transfer error $\epsilon$ of Ref.~\cite{hastrup_universal_2022}, defined through
\begin{equation}
  \hat U \lvert 0\rangle_{Q}^{\otimes n}\lvert\psi\rangle_{O}
  = \sqrt{1-\epsilon}\;\lvert\Psi\rangle_{Q}\lvert 0,\Delta\rangle_{O}
  + \sqrt{\epsilon}\;\lvert\Phi_\epsilon\rangle ,
  \label{eq:eps-def}
\end{equation}
where $\hat U=\hat U_{\mathrm{DV}\to\mathrm{CV}}^\dagger$, $\lvert\Psi\rangle_Q$ is the normalized qubit state conditioned on finding the oscillator in $\lvert 0,\Delta\rangle_O$, and the residual state satisfies $(I_Q\otimes {}_O\!\langle 0,\Delta\rvert)\lvert\Phi_\epsilon\rangle=0$. Thus $\epsilon$ is the probability that the oscillator is \emph{not} left in the reference state. At $\epsilon=0$, the oscillator is disentangled from the register. Figure~\ref{fig:lambda-choice} shows $1-\epsilon$ for CV-to-DV conversion of the oscillator Fock states $\lvert 0\rangle_O$ and $\lvert 1\rangle_O$, computed with the transfer sequence described in the main text. The maxima lie near $\Delta=0.76,0.43,0.25$ for $\lvert 0\rangle_O$ and $\Delta=0.98,0.54,0.32$ for $\lvert 1\rangle_O$ at $n=2,3,4$, respectively. For the four-qubit vacuum input, the reference value $\Delta=0.26$ used in the main text is also near the maximum.

The residual error at the optimum arises from the finite sampling window and nonzero grid spacing of the $2^n$-dimensional register. The oscillator cutoff used here is 200. The error decreases with an increase in qubit register size, from $\epsilon=0.109$ at $n=2$ to $0.039$ at $n=4$ for the vacuum state.

Ideally, DV-to-CV conversion leaves the oscillator carrying the transferred qubit state and the qubits disentangled from it in $\lvert0\ldots0\rangle$. For this direction, we therefore choose $\Delta$ using the oscillator purity $\mathrm{Tr}\,\rho_{O}^{2}$ and the probability $P(\lvert0\ldots0\rangle)$ that the qubits are reset. For the DV-to-CV experiments and corresponding simulations, we fix $\Delta=2$ and $r=1$. At these values, the simulated purity is approximately $0.90$ and the reset probability is approximately $0.95$ for all three inputs (Fig.~\ref{fig:purity-da}). Larger spacings continue to improve both figures (the purity reaches $0.97$ at $\Delta=4$ and $0.99$ at $\Delta=6$), but the required oscillator displacement grows as $\Delta 2^{n}$, limiting the spacing on a given device.

\subsection{Characteristic and Wigner functions for two-qubit DV-to-CV transfer}
\label{sec:two-qubit-phase-space}
For the input $\lvert ++\rangle$, all four computational-basis amplitudes are $1/2$. At $\Delta=2$, the DV-to-CV transfer encodes these amplitudes in four wavepackets centered at $q=-3,-1,1,3$.

\begin{figure}[!htbp]
  \centering
  \includegraphics[width=\linewidth,pagebox=cropbox,clip]{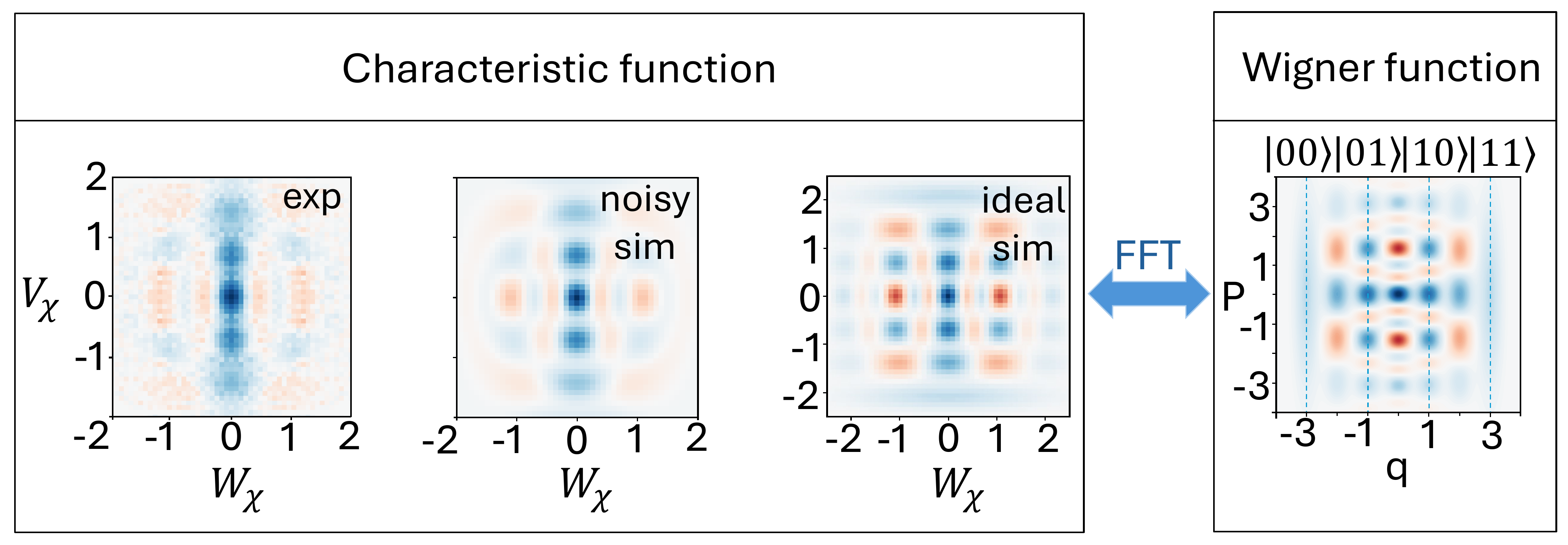}
  \caption{\textbf{Characteristic and Wigner functions after two-qubit DV-to-CV transfer.} For the input $\lvert ++\rangle$ with $\Delta=2$ and $r=1$, the first three panels show, from left to right, the measured characteristic function, the simulation including motional dephasing, and the ideal simulation. The rightmost panel shows the Wigner function obtained from the ideal characteristic function by a fast Fourier transform (FFT). The dashed lines at $q=-3,-1,1,3$ correspond to $\lvert 00\rangle$, $\lvert 01\rangle$, $\lvert 10\rangle$, and $\lvert 11\rangle$, respectively.}
  \label{fig:2Q-wig}
\end{figure}

In Fig.~\ref{fig:2Q-wig}, the central peak follows from $\chi(0)=1$ for any normalized state. The side peaks probe coherence between wavepackets. A displacement by one grid spacing along $q$ brings three pairs of neighboring wavepackets into overlap. Their contributions add constructively because the input amplitudes have the same phase. The measured side peaks are weaker than in the ideal simulation, consistent with the loss of contrast in the simulation with motional dephasing.

The rightmost panel shows the Fourier transform of the \emph{ideal} characteristic function. Each pair of wavepackets produces interference fringes along the momentum axis midway between their centers. For example, the packets at $q=-1$ and $q=1$ contribute fringes at $q=0$. An incoherent mixture with the same populations would lack these interference terms.

\bibliographystyle{apsrev4-2}
\bibliography{references}